# Demonstration of 250-nm Linewidth Shift Registers With 363 168 Josephson Junctions and Evaluation of Flux Trapping

Sergey K. Tolpygo, *Senior Member, IEEE*, Evan B. Golden, and Vasili K. Semenov

***Abstract*—We report the design, fabrication, and electrical testing of superconductor integrated circuits – AC-biased single flux quantum (SFQ) shift registers – comprising 90 792 bits and 363 168 Josephson junctions (JJs) on 5 mm × 5 mm chips, with a circuit density of $4.17 \times 10^6$ JJs/cm$^2$. This is 3.1 times the circuit density and 3.3 times the number of JJs of the shift registers previously used for flux trapping characterization. The circuits were fabricated using the MIT Lincoln Laboratory SC1 process with a 250-nm minimum linewidth of inductors and 300-nm interlayer vias. In the shift register bit-cells, we implemented small rectangular openings in the superconducting ground planes below and above inductors and AC transformers inside the cells to increase the self- and mutual inductances, and also used 500-nm-wide slit-type moats placed periodically between the rows of cells for flux sequestration. The full register operated with clock margins of about ±35%. The lower margin did not depend on the bit length of the register, whereas the upper margin decreased by about 10% between 936 and 90 792 bits. The circuit immunity to parasitic flux trapping was investigated using thermal cycling in a residual field of approximately 1 µT inside a single mu-metal shield on a commercial closed-cycle cryocooler, monitoring the first 3276 bits of the register. These bits were fully operational in the same range of clock amplitudes in 174 out of 180 cooldowns (97%); the circuit was not operational in the other six cooldowns. The circuit design and fabrication details as well as the operating margins and their stability across thermal cycles are reported.**

## I. INTRODUCTION

INCREASING integration scale of superconductor electronics (SCE) is of paramount importance for all its applications, especially for classical digital, neuromorphic, and quantum computing. The largest circuits demonstrated so far in SCE have about one million Josephson junctions (JJs) – active devices in SCE – per circuit at a device number density of about $1.3 \times 10^6$ JJs/cm$^2$ [1], [2], [3]. Both parameters are about four to five orders of magnitude lower than the corresponding parameters in semiconductor electronics using complementary metal-oxide-semiconductor (CMOS) transistors.

Increasing integration scale in SCE can be achieved by the same methods as in CMOS – by advancing the fabrication processes towards decreasing the size of devices and other circuit features and increasing the overall density of circuit components. It appears, however, that solutions to the SCE scaling problem are not purely on the fabrication technology side because decreasing distances between all circuit components (increasing the circuit density) may exacerbate cross coupling [3] and interactions with magnetic flux accidentally trapped in superconducting layers of the circuit or intentionally sequestered in the dedicated flux-trapping moats [4], [5]. For instance, optimization of a compact Josephson memory cell with only two junctions and a two-junction nondestructive readout in [6] required accounting for mutual inductance between six pairs of inductors. The full inductance matrix grows quickly with increasing the number of components in the logic/memory cells, and their layout optimization becomes a challenging task even for the most advanced inductance extraction software [7], [8].

Because of an unfavorable scaling of inductance and mutual inductance with the feature size and distance between the features [3], [9], [10], achieving the required inductance and mutual inductance values in miniaturized cells often requires opening perforations in the ground planes under and/or above the stripline-type inductors [6] – superconducting wires sandwiched between two connected superconducting ground planes – to increase inductance and mutual inductance [9], [10]. Magnetic flux can be randomly trapped in these openings upon cooling the circuit in a nonzero magnetic field and potentially compromise the circuit operation. Decreasing the cell size implies that the dedicated flux-trapping moats, usually located between the adjacent cells, become closer and hence couple stronger to the active circuitry, which may also compromise the circuit margins of operation [11], [12], [13], [14], [15]. From the point of view of captured flux-to-circuit coupling, the

Manuscript receipt and acceptance dates will be inserted here. This material is based upon work supported under Air Force Contract No. FA8702-15-D-0001 or FA8702-25-D-B002. *(Corresponding author: Sergey K. Tolpygo, email: sergey.tolpygo@ll.mit.edu).*

S.K. Tolpygo is with the Lincoln Laboratory, Massachusetts Institute of Technology, Lexington, MA 02421, USA (email: sergey.tolpygo@ll.mit.edu).

E.B. Golden is with the Department of Electrical Engineering and Computer Science, Massachusetts Institute of Technology, Cambridge, MA, USA (email: ev27470@mit.edu).

V.K. Semenov is with the Department of Physics and Astronomy, Stony Brook University, Stony Brook, NY 11794, USA (email: vasili.semenov@stonybrook.edu).

difference between inductance-increasing openings in the ground planes and flux-trapping moats becomes purely in naming and shape.

Regularly structured circuits like shift registers and memory arrays are routinely used to characterize fabrication yield of the advanced fabrication processes for superconductor electronics and for flux trapping diagnostics [1], [16]-[22]. To address the challenges in increasing the integration scale of SCE, we designed, fabricated, and investigated SFQ shift registers with 3.1 times the circuit density and 3.3 times the JJ count of the registers [16] previously used to characterize flux trapping in the SFQ5ee fabrication process developed at MIT Lincoln Laboratory [23]. We describe the design of the register cells and flux-trapping moats, present the operating margins measured along the register, and evaluate the effect of flux trapping using multiple thermal cycles.

## II. CIRCUIT DESIGN

### *A. Shift Register Bit-Cell Schematics and Operation*

The shift registers employ AC-biased SFQ cells, introduced in [17], [1] and shown in Fig. 1. The cell operation proceeds over one AC clock cycle in three steps. First, using Input A, a single flux quantum (data “1”) is written into the cell between Josephson junctions J1 and J2; the fluxon stays there because the induced circulating current is insufficient to switch J2. Second, when a positive half-period of the AC clock is applied, the AC clock current in J2 adds to the circulating current; J2 switches, pushing the fluxon through the non-quantizing loop between J2 and J3 into a stable position between J3 and J4. The fluxon cannot advance further since J4 is negatively biased (current flows out of the ground). Third, when a negative half-period of the AC clock is applied, the AC clock current in J4 adds to the circulating current; J4 switches, producing an output SFQ pulse to the next cell in the register. As a result, all information in the entire N-bit register is shifted by one cell per AC clock cycle.

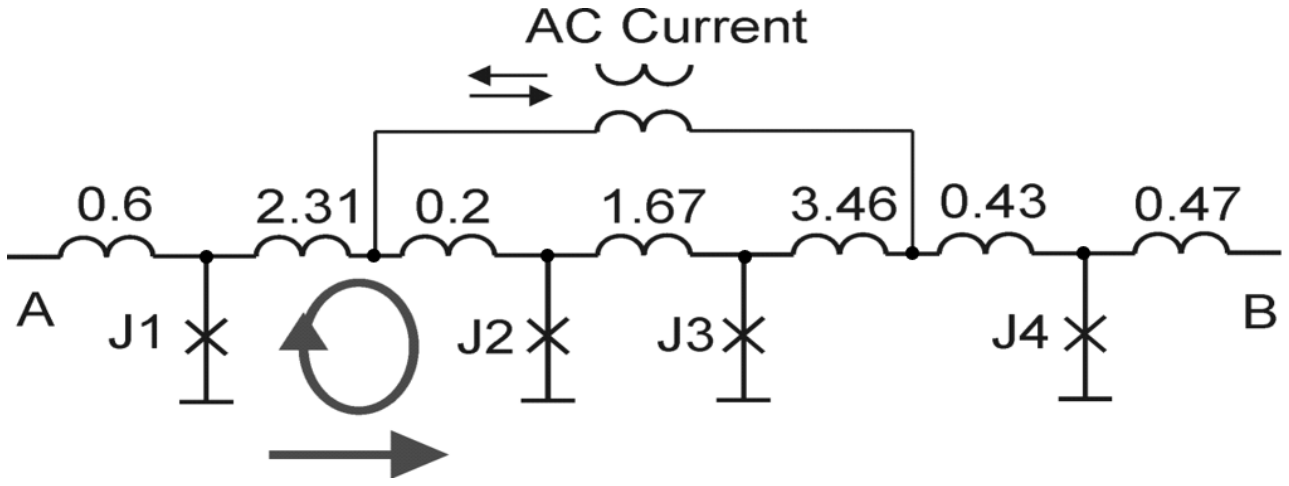

Fig. 1. Circuit diagram of a unit cell (single bit) of the AC-biased shift register; after [17] and [1]. J1–J4 are Josephson junctions with a critical current of 125 µA. The AC clock current is coupled into the cell through a transformer. Inductance values are in normalized PSCAN2 units [24]; one unit corresponds to 2.63 pH. The red arrows show the circulating current of a stored flux quantum and the direction of data propagation from input A to output B.

### *B. Prior Generations of the Shift Register Cells*

Multiple versions of the shift registers with various length and device density have been designed, using the unit cell in Fig. 1 since its introduction in [17], to assess progress in the fabrication process development. Their review and comparison are given in [25] and [16]. In particular, shift registers fabricated in the 250-nm linewidth process with a circuit density of $4.2 \times 10^6$ JJs/$cm^2$ using resistively shunted JJs, and $7.4 \times 10^6$ JJs/$cm^2$ using self-shunted JJs, were reported in [25]. However, measurements of the register with resistively shunted JJs were not presented in [25]. They are presented in this work for the first time. The most thoroughly studied are the shift registers fabricated in the SFQ5ee process [23], [26], with a cell size of 20 µm × 14 µm, a 0.4-µm linewidth of inductors, and a circuit density of $1.33 \times 10^6$ JJs/$cm^2$ [16]. These registers use 36 µm × 1 µm flux-trapping moats placed between the adjacent rows of the register on a 40 µm × 15 µm pitch. Extensive electrical characterization of over 130 registers using repeated thermal cycling as well as direct visualization of magnetic flux expulsion into the moats of various configurations [27] have shown that narrow slit-type moats are highly efficient in sequestering flux and preventing flux trapping as Abrikosov vortices in the circuit ground planes. Similar slit-type moats have been adapted for the new 250-nm linewidth shift register.

### *C. 250-nm Linewidth Shift Register*

The new shift register was implemented in the MIT Lincoln Laboratory SC1 fabrication process [26], [28] with a minimum linewidth of 250 nm and a via diameter of 300 nm. Each chip contains two registers: a 32-bit register and a 90 792-bit register with 363168 JJs. The parameters of the new register and of the registers studied in [16] are compared in Table I.

TABLE I
Parameters of the AC-Biased Shift Registers

| Parameter | Registers in [16] | This work |
| --- | --- | --- |
| Fabrication process | SFQ5ee | SC1 |
| Inductor linewidth | 0.4 µm | 0.25 µm |
| Cell size | 20 µm × 14 µm | 12 µm × 7.4 µm |
| Cell pitch including moats | 20 µm × 15 µm | 12 µm × 8 µm |
| Moat width | 1 µm | 0.5 µm |
| Circuit density (JJs/$cm^2$) | $1.33 \times 10^6$ | $4.17 \times 10^6$ |
| Number of JJs | 108 500 | 363 168 |

The 90 792-bit register occupies a 2.8 mm × 3.1 mm area of the 5 mm × 5 mm chip shown in Fig. 2. The JJ count of 363168 includes only the JJs in the register cells and does not include the JJs in the input and output converters and splitters.

The unit cell shown in Fig. 3 is a scaled version of the cell used in [1] and in the previous 108 500-JJ registers in [16]. Reducing the minimum linewidth from 0.4 µm to 0.25 µm shrank the cell from 20 µm × 14 µm to 12 µm × 7.4 µm. Including the area occupied by the moats, the cell pitch decreased from 20 µm × 15 µm to 12 µm × 8 µm, and the circuit density, defined as four JJs per area of the cell pitch, increased from $1.33 \times 10^6$ JJs/$cm^2$ to $4.17 \times 10^6$ JJs/$cm^2$, a factor of 3.1. This is more than the factor of ~2.6 expected from the linewidth scaling alone. The cell has multiple rectangular openings in the ground planes above and below the inductors to adjust their values without increasing their length and area, and above and below a part of the AC clock transformer (at the bottom of the cell) to increase the mutual coupling between the primary formed on layer M5 and the secondary formed on layer M6. These and other small layout adjustments, e.g., decreasing the minimum spacing to 300 nm, via size and via metal surround, allowed us to achieve a larger increase in the circuit density than that following from the inductor linewidth reduction.

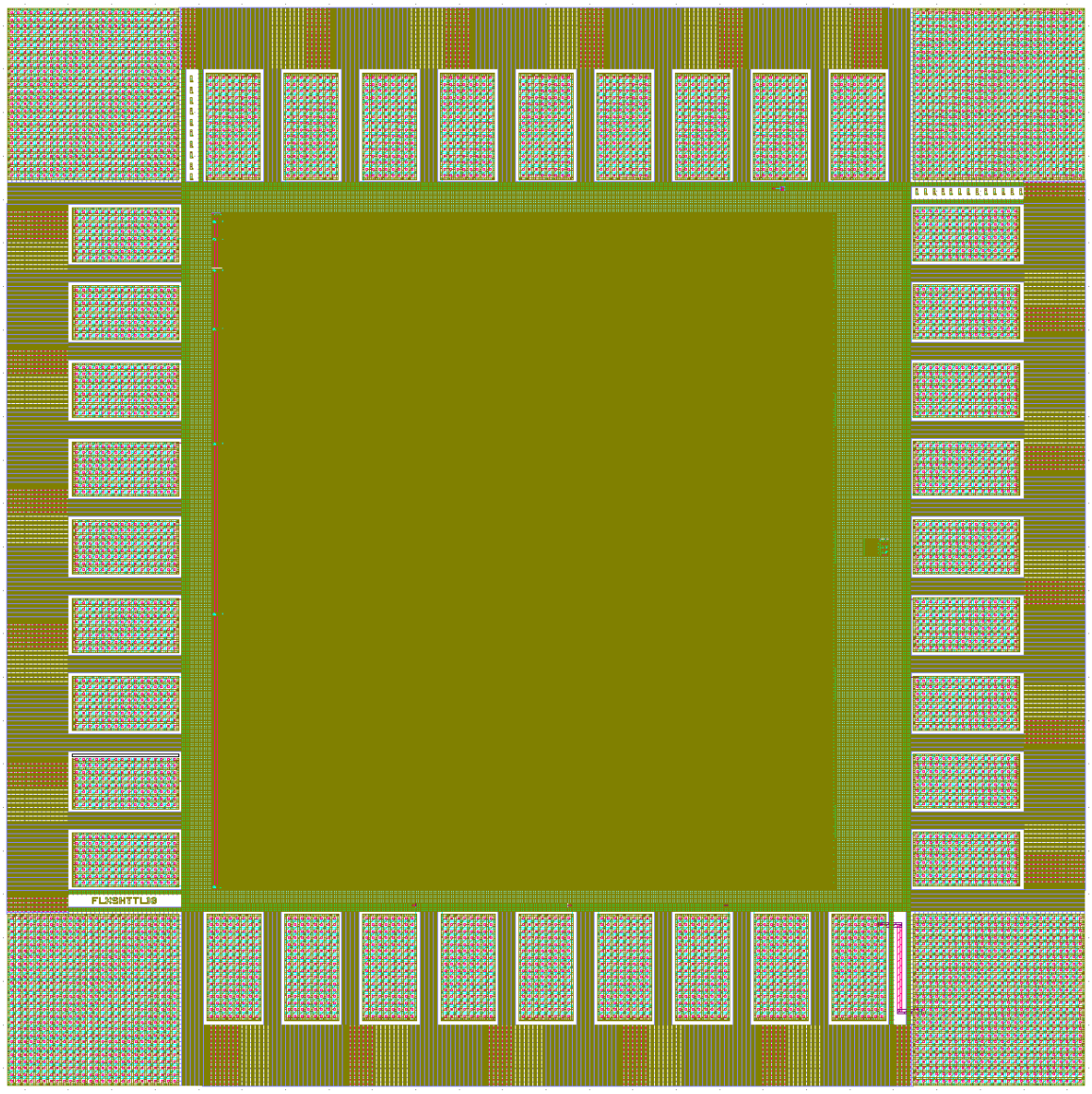

Fig. 2. Layout of the 5 mm × 5 mm chip with 250-nm linewidth shift registers. The 90 792-bit register occupies the 2.8 mm × 3.1 mm area in the center. A 32-bit register is located on the right, close to the contact pads, which are the rectangles along the chip edges.

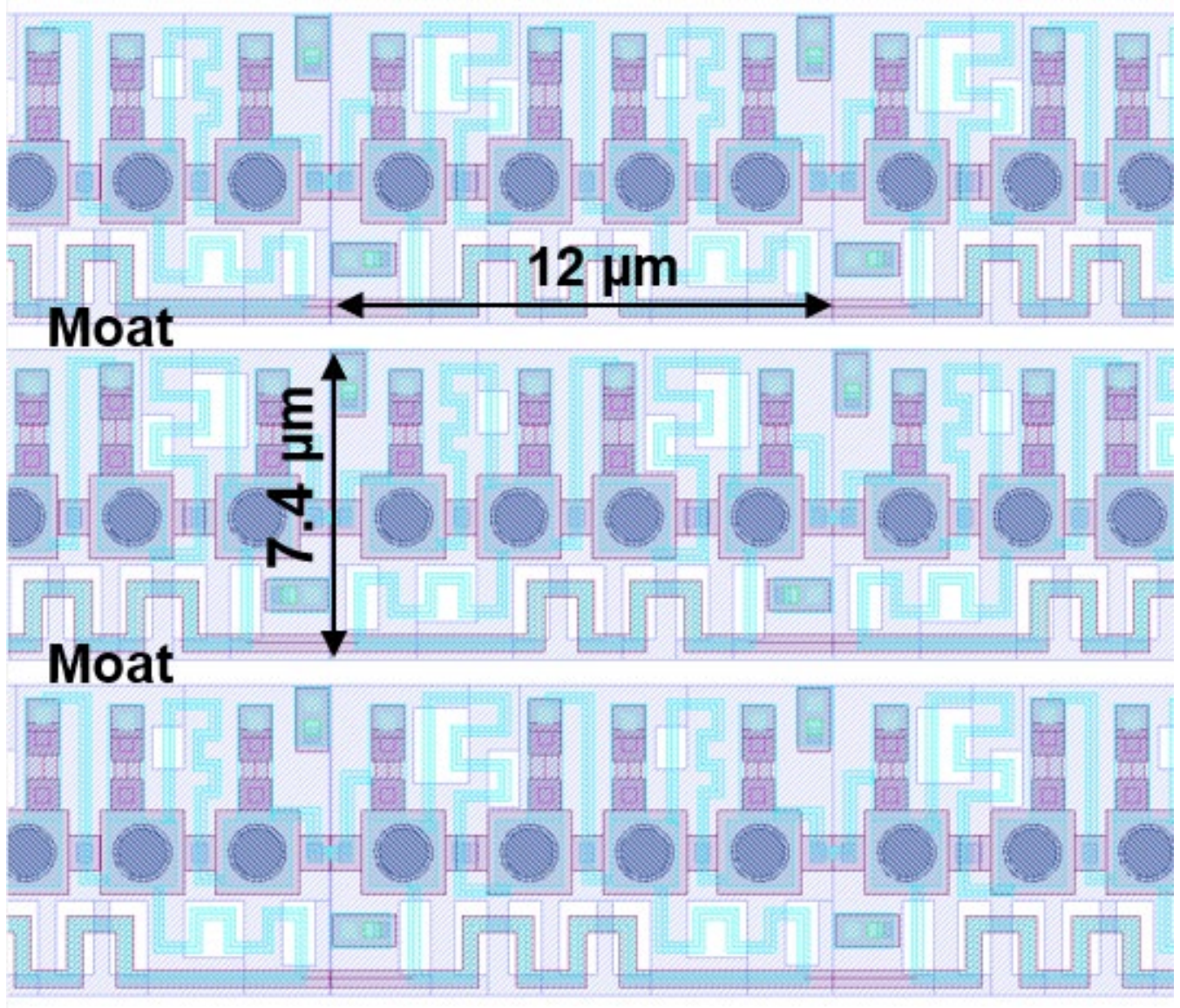

Fig. 3. Layout of a fragment of the 250-nm linewidth shift register showing three rows of unit cells. The arrows mark the 12 µm × 7.4 µm cell. The circles are Josephson junctions, four per cell, and the white rectangles are openings in the ground planes. The 36-µm-long slit-type moats in the ground planes are also marked. These moats are intended for magnetic flux sequestration during the circuit cooldown. The moats in the two ground planes are congruent and placed between the rows of cells. The moats in the rows are separated by 4-µm-long bridges. Each moat is shared between six adjacent cells.

The slit-type 0.5-µm-wide moats run along the rows of cells on a 16-µm row pitch and are shared between four adjacent cells. Slit-type moats occupy less than 2% of the circuit area. The rows of cells are connected in a serpentine. To nondestructively monitor propagation of data in the register and measure the operating margins as a function of the register length, the circuit has intermediate output taps after cells 936, 3276, 7488, 15 444, 30 888, and 53 820, each consisting of a splitter and an SFQ-to-DC converter, and the final output after cell 90 792. The input DC-to-SFQ converter and the first two taps sit at the top left corner of the array, partially shown in Fig. 4.

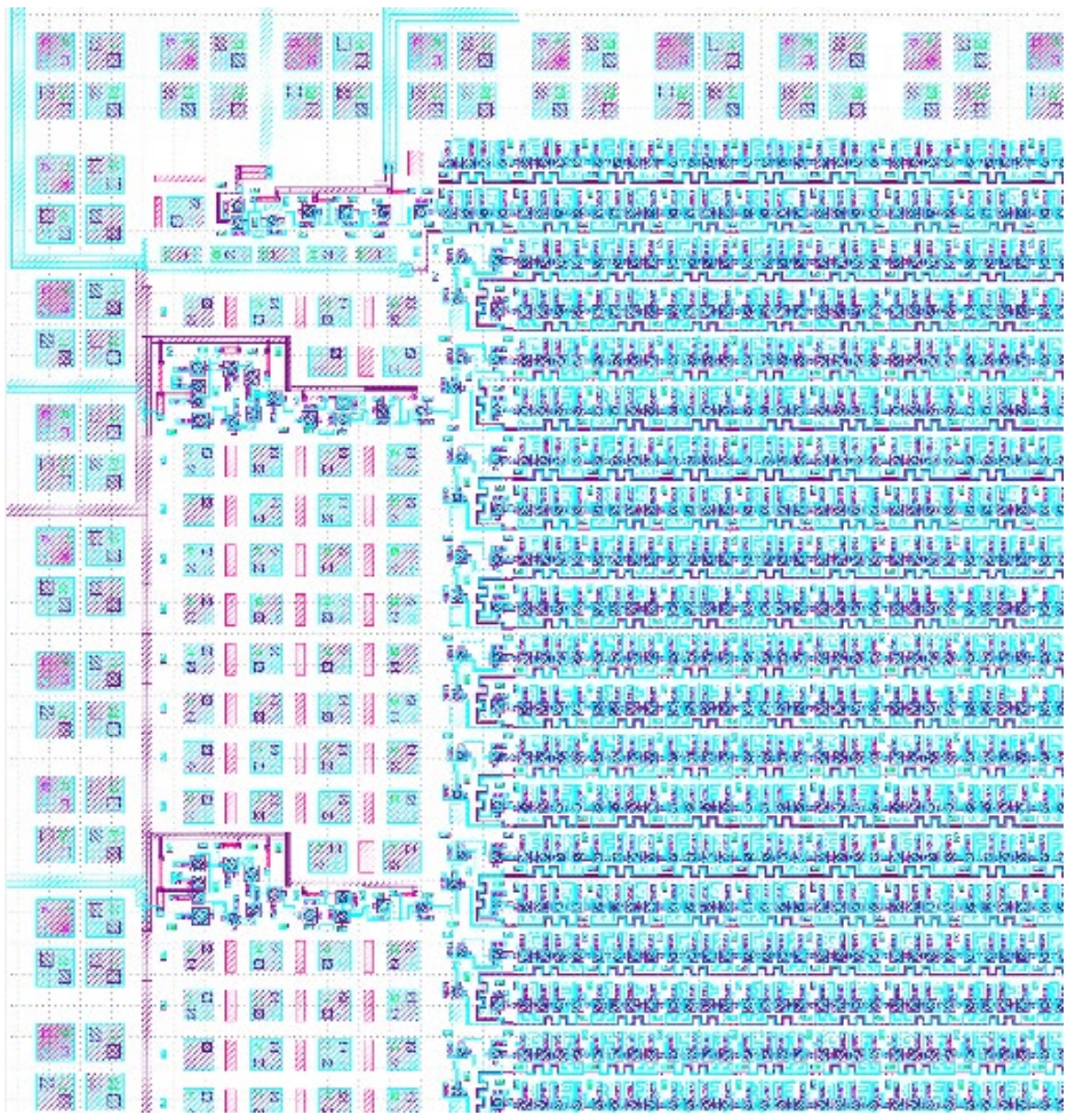

Fig. 4. Layout of the top left corner of the 90 792-bit register, showing the input DC-to-SFQ converter, the first two intermediate output taps, and the rows of cells connected in a serpentine.

## III. CIRCUIT FABRICATION

The shift registers were fabricated in the MIT LL SC1 process [26], [28], with a minimum linewidth of 250 nm and 300-nm square vias. The layer stack starts from the bottom ground plane, layer M4, and proceeds to the top ground plane, layer M7. The main difference between this process and the widely used SFQ5ee process [23], besides the smaller feature sizes, is that the junction shunt resistors are located below layer M5, the bottom electrode of the Josephson junctions. The Josephson critical current density is 100 $\mu A/\mu m^2$, so the junctions with the critical current of 125 µA have an effective diameter of about 1.26 µm. The shunt resistors and the thicknesses of the $SiO_2$ interlayer dielectric are the same as in the SFQ5ee process [23]. A stripline M5aM4bM7 (signal wire on layer M5 above the M4 and below the M7 ground planes) was used for the AC clock current delivery. It is visible in Fig. 3 as a meandering line going along the bottom edge of each cell near the long moats. Each cell has an AC transformer with the M6 secondary wire coupled to the M5 common primary wire. The coupling was enhanced by etching openings in the ground planes under and above a part of the transformer, visible as white rectangles in Fig. 3.

Small rectangular openings in the ground planes were also etched under parts of the cell inductors to increase their inductance values and thereby reduce the occupied area and increase the circuit density [6], [10]. It was of great interest to investigate whether these inductance-adjusting openings would end up a source of significant flux trapping in the circuit, which would make this circuit densification approach unacceptable, or not.

## IV. EXPERIMENTAL RESULTS

### *A. Register Operation*

Two chips were tested, and both were fully operational. Each chip was wire-bonded to a printed circuit board and tested at 4.2 K in a closed-cycle cryocooler at a clock frequency of 100 kHz. The data presented below are from the first chip.

Figure 5 shows the propagation of a data pattern applied at the input along the 90 792-bit register, as monitored at all seven outputs. The output waveforms reproduce the input pattern with the expected number of clock cycle delays, confirming correct circuit operation. The pattern appears at each output with a delay, in timesteps, of twice the cell number, which corresponds to two samples per clock period. It reaches the final output after 181 584 timesteps, as expected for 90 792 clock periods. The output swing is approximately 0.25 mV at every SFQ-to-DC converter.

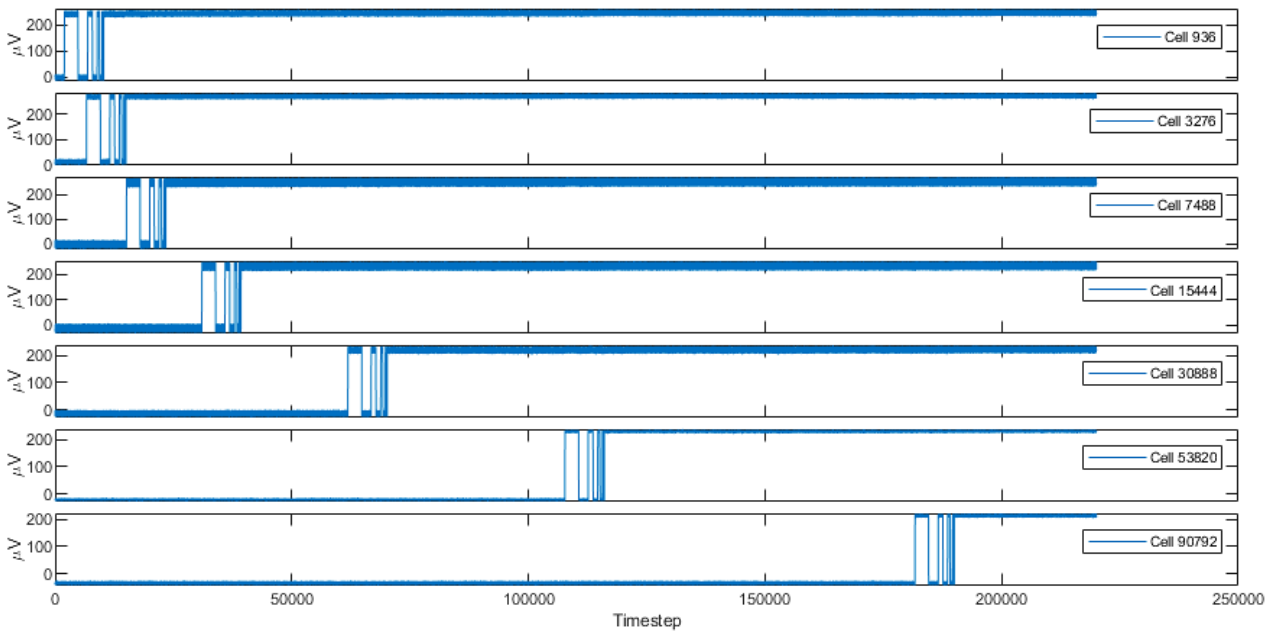

Fig. 5. Measured output voltages of the SFQ-to-DC converters at the seven outputs of the 90 792-bit register, from cell 936 (top) to cell 90 792 (bottom), for a data pattern applied at the input. The pattern appears at each output with a delay of two timesteps per cell, corresponding to the positive and negative half periods of the ac clock, and reaches the final output after 181 584 timesteps.

### *B. Operating Margins*

Operating margins were measured with the input DC-to-SFQ bias and input amplitude both set at 500 µA, and the SFQ-to-DC bias set between 1 mA and 1.75 mA per tap. With a symmetric global AC clock, that is, with equal amplitudes of the positive and negative half-periods and no DC offset, the full register operates from about 1.9 mA to 4.0 mA, or roughly ±35% around the center, as shown in Fig. 6. Operation of the full register shows that all 363168 JJs in its cells are functional. The most important, lower margin is the same at every tap. The lower margin characterizes the threshold ac clock amplitude required to transmit data “1” from cell to cell along the entire shift register. The upper margin characterizes a clock amplitude at which a cell either generates inside an extra SFQ pulse (false “1”) or the correct data “1” is transmitted by more than one cell along the register. The upper margin decreases with the register length, from about 4.4 mA at cell 936 ($\pm$40% from the margin center) to about 4.2 mA ($\pm$38%) at the intermediate taps, and just under 4.0 mA ($\pm$35% from the margin center) at cell 90 792, which narrows the operating region by about 18%. There is no abrupt loss of margin between the taps. A decrease of the margins with the number of cells is expected because the margins of a long register are limited by its weakest cells [1]. The larger decrease at the last tap corresponds to the largest number of cells added between two consecutive taps, 36 972, and is roughly consistent with the increase in the number of cells.

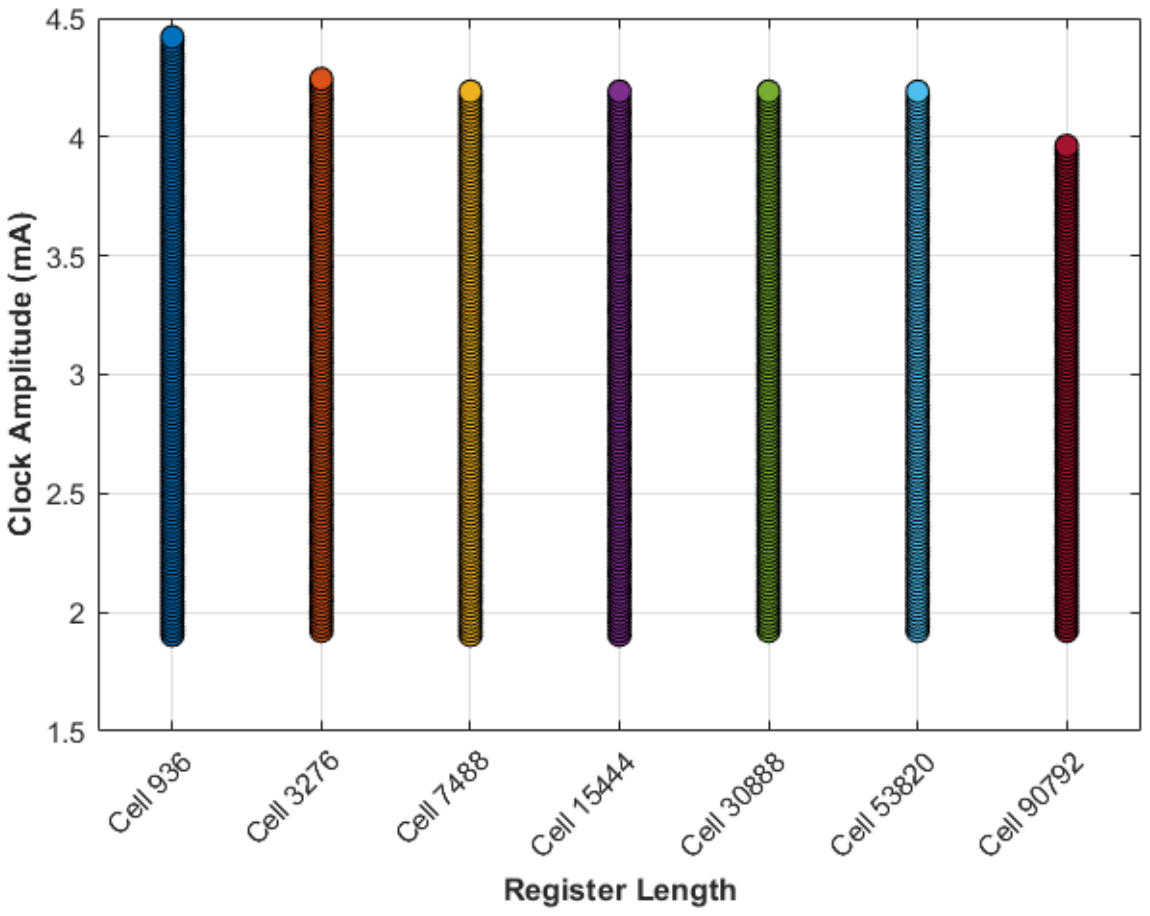

Fig. 6. Operating margins of the amplitude of the symmetric global AC clock, measured at the seven outputs of the register. Each column of markers spans the clock amplitudes at which the register operated correctly up to the indicated cell. For the full register, the margins span from about 1.9 mA to 4.0 mA.

### *C. Thermal Cycle Stability and Flux Trapping*

To test for flux trapping, the chip was thermally cycled 180 times in a residual field of approximately 1 µT, inside a single mu-metal shield on a commercial closed-cycle cryocooler. The field component perpendicular to the chip was measured using superconducting quantum interference filter (SQIF) magnetometers. In each thermal cycle, the chip was warmed up to 12 K and then cooled to 8 K at a rate of 0.1 K/s. For a perpendicular field of this magnitude, about 4200 flux quanta thread the area of the register on each cooldown, that is, about one per 22 cells. After each cooldown, the clock amplitude was stepped from 2 mA to 5 mA in 0.25-mA increments, and operation was checked at cells 936 and 3276, that is, for the first 3276 cells of the register, which contain 13 104 JJs. Only these two taps were monitored because the test time of the sequential register increases proportionally to the number of cells, and testing the full register after every cooldown would take considerably longer. The lower margin of about 1.9 mA was not probed in these measurements.

The results are shown in Figs. 7 and 8. In 174 of the 180 cycles, both taps operated correctly at all clock amplitudes from 2.0 mA to 4.0 mA. At 4.25 mA, near the upper margin, both taps operated in 169 cycles. At 4.5 mA and above, beyond the upper margin in Fig. 6, operation depended on the cooldown: the tap at cell 936 operated in 35, 50, and 49 cycles at 4.5 mA, 4.75 mA, and 5.0 mA, respectively, and the tap at cell 3276 in 27, 36, and 35 cycles. Thus, within the 0.25-mA step, no cycle-to-cycle change was observed between 2.0 mA and 4.0 mA, whereas the upper margin varied between cooldowns by about ±0.25 mA.

In six cycles (21, 25, 26, 27, 29, and 47) the circuit was not functional at either tap. Five of these six cycles fall within nine consecutive cooldowns, which has a probability below $10^{-4}$ for independent random events and points to a common external cause. Excluding these six cycles, no flux-trapping-induced failures were detected in 174 cooldowns, which corresponds to an upper bound of 1.7% per cooldown at a 95% confidence level for the 3276 monitored cells. If the six cycles are instead counted as flux trapping events, the probability is 3.3% per cooldown, with a 95% confidence interval from 1.2% to 7.1%.

The results indicate that long slit-type moats used in the register effective sequester magnetic flux outside the active area of the register cells. Small changes in the upper margin from cooldown to cooldown can be probably attributed to flux trapping outside the moats because the simulated effect of flux sequestration in the moats on the margins is much smaller [13]. If this is the case, its is interesting that flux trapping shifts the threshold of the correct →incorrect cells operation at large clock amplitudes while it does not affect the threshold for the incorrect →correct operation at low clock amplitudes.

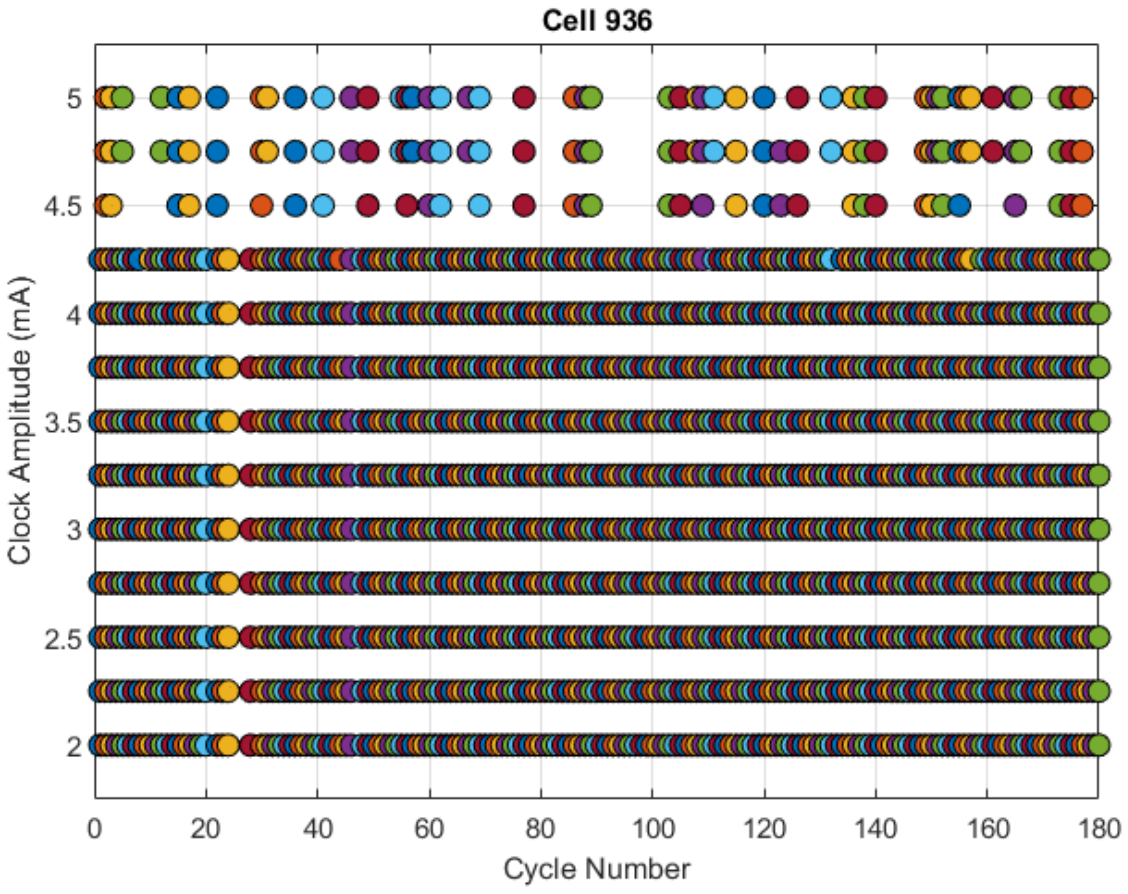

Fig. 7. Clock amplitudes at which the register operated correctly up to cell 936 in each of the 180 thermal cycles. Each marker indicates correct operation at that amplitude; the amplitude was stepped from 2 mA to 5 mA in 0.25-mA increments. Marker colors only distinguish successive cycles. There are no markers for cycles 21, 25, 26, 27, 29, and 47, in which the circuit was not functional.

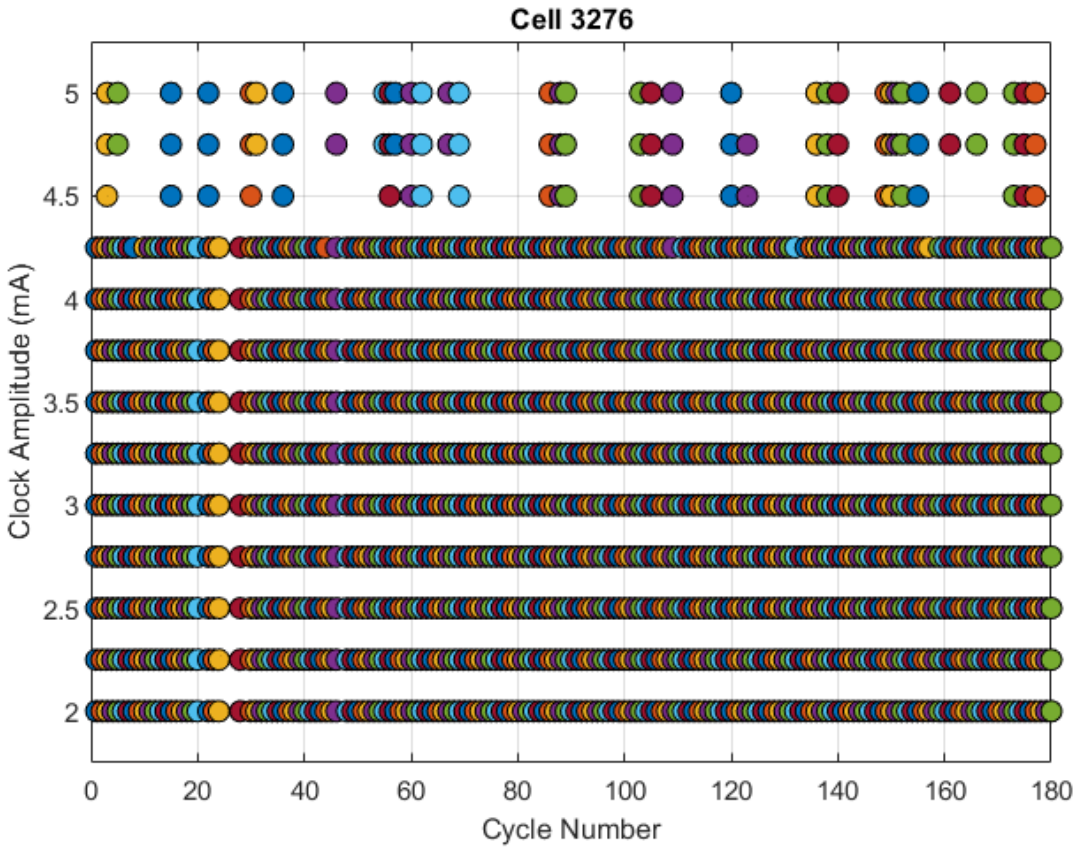

Fig. 8. Clock amplitudes at which the register operated correctly up to cell 3276 in each of the 180 thermal cycles. Markers and conditions are the same as in Fig. 7.

## V. CONCLUSION

We have demonstrated AC-biased SFQ shift registers with 90792 bits and 363168 Josephson junctions on 5 mm × 5 mm chips, fabricated in the MIT Lincoln Laboratory 250-nm linewidth SC1 process, with a circuit density of $4.17 \times 10^6$ JJs/$cm^2$. This is 3.1 times the circuit density and 3.3 times the number of junctions of the registers previously studied in the SFQ5ee process [16]. The full register operated with AC clock margins of about ±35%. The lower margin was independent of the register length, and the upper margin decreased by about 10% between 936 and 90792 bits.

The effect of flux trapping was evaluated for the first 3276 cells of the register using 180 thermal cycles in a residual field of approximately 1 μT inside a single mu-metal shield on a commercial closed-cycle cryocooler. These cells operated in the same range of clock amplitudes, from 2.0 mA to 4.0 mA, in 174 cooldowns (97%), whereas the upper margin varied between cooldowns by about ±0.25 mA. The circuit was not functional in the other six cooldowns, which we attribute to cryocooler issues. Hence, within the resolution of these measurements, neither the 0.5-μm-wide slit-type moats, occupying less than 2% of the circuit area, nor the small rectangular openings in the ground planes, used to increase the inductance of the stripline-type inductors and the mutual inductance of the AC clock transformers, compromised the operation of the monitored cells. Extending the thermal cycling tests to the output of the full register and to higher magnetic fields is the next step toward very large-scale superconductor integrated circuits.

## ACKNOWLEDGMENT

We would like to thank Vladimir Bolkhovsky and Ravi Rastogi for overseeing the wafer fabrication and help in the development of the SC1 process. We are also grateful to Mark Gouker for managing the project requiring the original development of the SC1 process and his interest in this work.

This material is based upon work supported under Air Force Contract No. FA8702-15-D-0001 or FA8702-25-D-B002. Any opinions, findings, conclusions or recommendations expressed in this material are those of the authors and do not necessarily reflect the views of the US Air Force and should not be interpreted as necessarily representing the official policies or endorsements, either expressed or implied, of the U.S. Government. Delivered to the U.S. Government with Unlimited Rights, as defined in DFARS Part 252.227-7013 or 7014 (Feb 2014). Notwithstanding any copyright notice, U.S. Government rights in this work are defined by DFARS 252.227-7013 or DFARS 252.227-7014 as detailed above. Use of this work other than as specifically authorized by the U.S. Government may violate any copyrights that exist in this work. The U.S. Government is authorized to reproduce and distribute reprints for Governmental purposes notwithstanding any copyright annotation thereon.